\documentclass[conference]{IEEEtran}

\usepackage[utf8]{inputenc}
\usepackage[T1]{fontenc}
\usepackage{amsmath, amssymb}
\usepackage{graphicx}
\usepackage{booktabs}
\usepackage{tabularx}
\usepackage{enumitem}
\usepackage{xcolor}
\usepackage{listings}
\usepackage{cite}
\usepackage{balance}
\usepackage{algorithmic}
\usepackage{placeins} 
\usepackage{xurl}
\usepackage[hidelinks]{hyperref}


\title{Same Hardware, New Trust: Towards Post-Quantum Secure Boot with U-Boot}
\author{
\IEEEauthorblockN{Sai Siril Ganjai, Ajesh Koyatan Chathoth}
\IEEEauthorblockA{Cybersecurity Center of Excellence, Eaton Corporation\\
1000 Cherrington Parkway, Moon Township, PA 15108, USA\\
\texttt{sirilganjai@eaton.com, AjeshKoyatanChathoth@eaton.com}}
}

\begin{document}
\maketitle

\begin{abstract}

Cryptographically relevant quantum computers pose a new threat of private key extraction in RSA-based firmware authentication. Although post quantum cryptography (PQC) is proposed as a mitigation to address this threat, adapting such PQC techniques into immutable classical Boot ROMs of embedded controllers is challenging. We implement and evaluate ML-DSA-65 kernel authentication in U-Boot for embedded devices whose immutable Boot ROMs still rely on classical signatures. U-Boot extracts the signing key from a self-signed X.509 certificate, checks the SHA-256 digest of the complete DER-encoded Public key (SPKI) against an independently supplied hash, and verifies the detached kernel signature. We also propose a two-phase deployment protocol that separates protected hash provisioning from activation of ML-DSA enforcement. On a Raspberry Pi~4 Model~B, verification of the same 28{,}916{,}224-byte uncompressed kernel took 283~ms with RSA-2048 and 1{,}925~ms with ML-DSA-65. The ML-DSA-65 path took $6.8\times$ as long as the RSA-2048 path. These measurements include certificate parsing, SPKI hashing and pin comparison, and signature verification; they do not isolate the cost of the signature algorithm. The Raspberry Pi experiment used unsigned U-Boot and an unprotected hash loaded from an SD card. The results characterize kernel authentication in a research prototype; they do not establish full-chain post-quantum secure boot.

\end{abstract}


\section{Introduction}
\label{sec:introduction}
Secure boot authenticates executable stages before transferring control to them. On platforms with a hardware-rooted boot chain, immutable Boot ROM code uses a provisioned public key or public-key digest, commonly held in one-time programmable (OTP) storage, to authenticate the initial mutable boot stage. A stored digest authorizes the supplied public key; it is the public key, not the digest alone, that verifies the signature. Each authenticated stage can then verify the next stage, extending the chain of trust toward the operating system (OS)~\cite{Chandar}. Such a chain also requires protected verification policy and coverage of all security-relevant boot inputs.

Boot-time authentication complements other embedded-system protection mechanisms~\cite{melnyk2025hardware}. Das U-Boot~\cite{uboot} provides Verified Boot support for signed firmware images~\cite{uboot-vboot}. Whether its verification keys, configuration, and executable are protected by a hardware root of trust depends on the platform and deployment; enabling a U-Boot signature-verification command alone does not establish that protection.

Shor's algorithm~\cite{shor1994}~\cite{shor1997}~\cite{9250806}, executed on a sufficiently capable fault-tolerant quantum computer, would enable factoring of RSA moduli and computation of elliptic-curve discrete logarithms. An attacker with such a cryptographically relevant quantum computer (CRQC) and the corresponding public key could forge signatures accepted by an RSA- or ECDSA-based verifier. The attack requires the public key, which is commonly distributed with signed artifacts; an OTP digest alone is not an RSA modulus and cannot directly be factored.

Long device lifetimes and lengthy migration cycles motivate preparation before a CRQC becomes available; the date of that capability remains uncertain. The ``harvest now, decrypt later'' concern~\cite{hndl} applies primarily to confidentiality of captured ciphertext. For firmware signatures, the relevant concern is future forgery of executable updates and boot stages under long-lived classical keys, not later decryption of previously signed firmware.

NIST has standardized ML-DSA (Module-Lattice-Based Digital Signature Algorithm, FIPS~204)~\cite{fips204}, but deployment must account for the existing boot architecture. Vendor-specific secure-boot documentation, including TI~\cite{ti_secureboot}, Qualcomm~\cite{qualcomm_secure_boot}, and Renesas~\cite{renesas_secureboot}, is relevant to determining a particular device's capabilities. Here we address the deployment case in which an immutable Boot ROM authenticates mutable boot stages with RSA and cannot be upgraded to ML-DSA. This is a target-platform assumption, not a claim that every current or future SoC has the same limitation.

Our layered design retains classical authentication of U-Boot in the intended deployment and adds ML-DSA verification of the kernel. The firmware-signature check is post-quantum, but its enforcement remains conditional on the integrity of U-Boot, its policy, and its trust anchor. The experiment isolates this software verification path; it does not demonstrate hardware-rooted boot or resistance to replacement of U-Boot after RSA compromise.

\begin{figure*}[t]
\centering
\includegraphics[width=\textwidth]{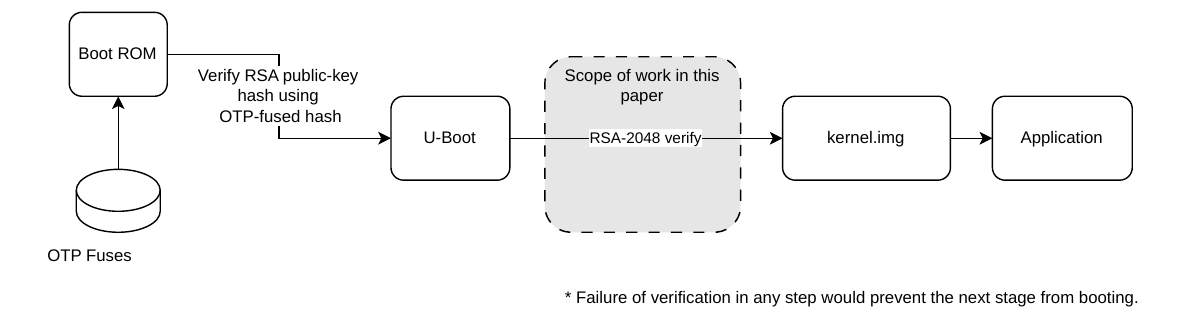}
\caption{Intended deployment context: each authenticated stage verifies the next. Complete chain validation is out of scope.}
\label{fig:generic-secureboot}
\end{figure*}

This paper makes the following contributions:
\begin{enumerate}[leftmargin=2em]
    \item We integrate an ML-DSA-65 verifier into U-Boot with a restricted X.509 parser and detached kernel-signature verification.
    \item We generate self-signed X.509 certificates that transport the signing public key for each algorithm, encoding the post-quantum key under the standardized \texttt{id-ML-DSA-65} identifier~\cite{rfc9881} rather than a proprietary format (Fig.~\ref{fig:cert-profiles}, Table~\ref{tab:sizes}).
    \item We apply the same certificate-based key-authorization policy to RSA-2048 and ML-DSA-65: SHA-256 of the complete DER-encoded SubjectPublicKeyInfo (SPKI) must match an independently installed 32-byte pin. The certificate is a required key-transport input, not a CA trust chain.
    \item We describe a two-phase migration protocol that provisions the SPKI pin before enabling ML-DSA enforcement. This protocol is a deployment proposal; secure-storage provisioning, live transition, and recovery are not implemented or evaluated.
    \item We characterize the security boundary and distinguish removal of per-image RSA verification from protection of the verifier itself. We do not claim a new hash-pinning primitive or full-chain quantum resistance.
    \item We evaluate the U-Boot verification path on Raspberry Pi~4 hardware and in ARM64 and RV64 QEMU system emulation, reporting verification latency, allocator-break growth, and authentication-artifact sizes with their respective measurement scopes.
\end{enumerate}

The remainder of this paper is organized as follows. Section~\ref{sec:survey} surveys related work. Section~\ref{sec:gap-analysis} states the integration questions and evaluation scope. Section~\ref{sec:proposed-solution} presents the verifier, threat model, and proposed migration protocol. Sections~\ref{sec:challenges} and~\ref{sec:tackling-challenges} describe implementation constraints and their treatment. Section~\ref{sec:experimental} presents the evaluation, followed by deployment discussion in Section~\ref{sec:discussion} and the conclusion.

\section{Literature Survey}
\label{sec:survey}

\subsection{Post-Quantum Cryptography Standards}

NIST's 2024 post-quantum standards include two digital-signature standards, ML-DSA (FIPS~204)~\cite{fips204} and SLH-DSA (FIPS~205)~\cite{fips205}, alongside the ML-KEM key-encapsulation standard. ML-DSA is lattice-based and SLH-DSA is stateless hash-based; ML-KEM is not a signature algorithm. We select ML-DSA-65 as a stateless signature scheme with a 1{,}952-byte public key and a 3{,}309-byte signature. It targets NIST security category~3, whose reference is the difficulty of key search against AES-192; this is not a claim of exactly 192 bits of quantum security. Relative performance and memory requirements depend on the implementation and platform, so we do not assert that ML-DSA has a universally optimal size and performance trade-off.

\subsection{Hybrid and Composite Signatures}

RFC~9881~\cite{rfc9881} defines ML-DSA algorithm identifiers and encodings for X.509 certificates and CRLs. Composite-signature proposals~\cite{composite-sigs} combine classical and post-quantum signature components under a specified verification policy. Requiring both components can retain authenticity when one component remains secure, provided the combiner and verifier are sound. This differs from hybrid key exchange in TLS~\cite{tls-hybrid}, which addresses session-key establishment rather than firmware signatures. It also differs from our layered deployment: classical authentication of U-Boot and ML-DSA authentication of a kernel are not two independent signatures on the same message. The evaluated per-kernel path uses only ML-DSA, not a composite signature.

\subsection{PQC on Embedded and Constrained Devices}

Embedded PQC benchmarking frameworks such as pqm4~\cite{pqm4} and work on Cortex-A implementations~\cite{bos2018} motivate evaluation on resource-constrained processors. Results depend on the algorithm revision, parameter set, implementation, clock, and message length. In particular, pre-standardization candidate measurements should not be presented as measurements of the final FIPS~204 algorithm without qualification. We therefore measure the integrated U-Boot path rather than infer its cost from isolated primitive results.

Paul and Scheible integrated pre-standardization PQC algorithms into OPC UA for industrial machine-to-machine communication, evaluating hybrid and PQC-only mutual authentication with X.509 certificates~\cite{paul2020opcua}. Their work demonstrates PQC integration in an embedded communication setting; its handshake and communication measurements address a different boundary from our boot-time kernel verification.

\subsection{Secure Boot Architectures}

U-Boot's Verified Boot~\cite{uboot-vboot} can authenticate Flattened Image Tree (FIT) images using keys and required-key policy in its control device tree blob (DTB). Protection of that DTB and U-Boot is a deployment requirement. Trusted Firmware-A (TF-A)~\cite{arm-tfa} also provides certificate-based firmware authentication infrastructure. Our experiment uses a separate U-Boot verification command and detached signatures rather than FIT configuration signatures. It does not establish the capabilities of all releases or downstream variants of either framework.

wolfBoot~\cite{wolfboot} is relevant prior work on PQC-capable bootloaders, including support for stateful hash-based signatures. Its supported algorithms and configurations must be assessed for a specified release; we do not characterize its support as exclusively hash-based or claim that PQC bootloader integration is unprecedented. Our focus is the measured cost and authorization policy of the particular U-Boot integration evaluated here.

\subsection{PQC Migration for PKI}

Barker et al.~\cite{nist-migration} discuss migration planning, while CNSA~2.0~\cite{cnsa2} specifies algorithm choices and transition expectations for its applicable systems. Those requirements should not be generalized to every IoT deployment or reduced to a single universal deadline for firmware signatures. Network-oriented studies address certificate transport overhead~\cite{kampanakis2024} and PQC benchmarking with crypto-agile migration for network security~\cite{alabdulla2026}; our evaluation instead targets bootloader-stage kernel authentication and reports the actual DER certificate and detached-signature sizes consumed by U-Boot.

\subsection{Related Embedded PQC Implementations}

Secure-boot architecture studies~\cite{gonzalez2024}, post-quantum TLS authentication studies~\cite{sikeridis2020}, and bootloader implementations~\cite{wolfboot} address related but distinct integration questions. A meaningful quantitative comparison requires matching the protected object, trust policy, payload, platform, and measurement boundary. We do not use this survey to establish a universal absence of earlier layered designs or claim a first implementation; the contribution is the concrete U-Boot integration and its scoped evaluation.

\section{Gap Analysis}
\label{sec:gap-analysis}

We focus on the following integration and measurement questions. These are the scope of this work, not claims that every prior proposal omits them.

\subsection{Immutable Classical Root of Trust}

For the deployment class considered here, a U-Boot update cannot change the Boot ROM's RSA verifier. Adding ML-DSA to a later stage therefore changes the kernel-authentication mechanism without upgrading the root of trust. The security argument must retain this distinction.

\subsection{Bootloader Integration Boundary}

The measured path must include more than lattice arithmetic: it parses a DER certificate, extracts and authorizes the SPKI, and verifies a detached kernel signature. The detached ML-DSA signature is a fixed-size FIPS~204 encoding, not an ASN.1-wrapped signature. Our integration is a research prototype, not a production-qualified secure-boot implementation.

\subsection{Layered Versus Composite Authentication}

Migration planning~\cite{nist-migration, cnsa2} must distinguish algorithms at different boot stages from a dual-signature policy over one artifact. Our experiment compares separate RSA-only and ML-DSA-only kernel-verification configurations; it does not benchmark an RSA+ML-DSA composite or transitional dual-signature path.

\subsection{Resource Measurements With Explicit Scope}

RAM budgets and startup deadlines are platform-specific. We report verification latency, allocator-break growth, and authentication-artifact sizes. These do not determine total boot time, peak heap or stack use, or verifier executable-size growth, and no universal boot-time deadline is assumed.

\subsection{Provisioning and Update Recovery}

A deployed device needs an authenticated way to install an anchor and replace the verifier without leaving an inconsistent boot state. We describe a staged protocol, but hardware security module (HSM) access, rollback-protected state transitions, and power-failure recovery require platform integration and are not evaluated here.

\subsection{Certificate Profile for Boot-Time ML-DSA}

The evaluated certificate profile uses standard X.509 encoding with restricted key extraction and SPKI pinning instead of CA-chain validation. Certificate expiry and revocation are not checked at boot. This is an explicit policy limitation: key revocation and rotation require a separately authenticated pin-update mechanism. The detached signature covers the kernel byte buffer, not an external manifest, boot arguments, or device tree.

\subsection{Summary}

Table~\ref{tab:gap-summary} distinguishes the evaluated features from deployment proposals and unmeasured properties.

\begin{table}[t]
\centering
\caption{Implementation and evidence scope of this work.}
\label{tab:gap-summary}
\footnotesize
\begin{tabularx}{\columnwidth}{@{}Xl@{}}
\toprule
\textbf{Capability} & \textbf{Status} \\
\midrule
X.509 extraction and SPKI pinning & Implemented/tested \\
Detached ML-DSA kernel verification & Implemented/tested \\
RSA baseline with the same pin policy & Implemented/tested \\
Verification latency and allocator-break growth & Measured \\
Certificate and detached-signature sizes & Measured \\
Two-phase field migration & Proposed only \\
TPM/HSM provisioning and anti-rollback & Not evaluated \\
Full-chain post-quantum secure boot & Not established \\
Peak RAM and total boot time & Not measured \\
\bottomrule
\end{tabularx}
\end{table}

\section{Proposed Solution: Layered PQC Secure Boot}
\label{sec:proposed-solution}

\subsection{Design Goals}
We separate the implemented verifier from a proposed two-phase deployment. Phase~1 would provision SHA-256 of the OEM's DER-encoded ML-DSA SPKI while the existing RSA update authority remains trusted. Phase~2 would install U-Boot with ML-DSA kernel verification enabled. The experiment starts with an offline-generated pin and evaluates the verification path, not these deployment transactions.

\paragraph{Platform constraints (deployment assumptions)}
The intended deployment has the following constraints; hardware-rooted enforcement is not demonstrated by the setup.
\begin{itemize}[leftmargin=1.5em]
    \item \textbf{Boot ROM immutability:} the target class has a classical RSA boot-authentication path that a U-Boot update cannot change.
    \item \textbf{No hardware modification:} the solution runs on existing silicon with software-only U-Boot updates.
    \item \textbf{Separate verification configurations:} we evaluate RSA-only and ML-DSA-only kernel verification in isolation. The ML-DSA build has no RSA fallback on that path. This does not make the whole device PQC-only, and backward-compatible transition handling is not evaluated.

\end{itemize}

\paragraph{Migration mechanism (proposed)}
The protocol separates installation of the anchor from enabling its enforcement.
\begin{itemize}[leftmargin=1.5em]
    \item \textbf{Phase~1 anchor provisioning:} an RSA-authenticated update would install a 32-byte SPKI pin into protected storage while RSA remains trusted. The experimental pins are instead generated offline; no authenticated on-device provisioning transaction is demonstrated.
    \item \textbf{Phase~2 ML-DSA verification:} the implemented verifier checks the certificate SPKI pin and detached ML-DSA kernel signature. Installing this verifier through a live authenticated field update remains outside scope.
\end{itemize}

\paragraph{Resource costs (measured)}
We quantify observed costs, not platform-independent limits.
\begin{itemize}[leftmargin=1.5em]
    \item \textbf{Minimal boot-time impact:} the added verification cost should remain within the target device's boot-time budget. We evaluate the integrated U-Boot verification path, rather than inferring deployment latency from isolated primitive timing (Table~\ref{tab:platform-summary}).
    \item \textbf{Memory characterization:} verification succeeds within the configured arenas. Allocator-break growth is reported, but peak heap, stack consumption, and suitability for smaller-memory devices are not established.
\end{itemize}

\paragraph{Security objectives (design intent)}
These depend on complementary infrastructure we do not implement or benchmark here.
\begin{itemize}[leftmargin=1.5em]
    \item \textbf{Verifier and policy integrity:} the kernel-authentication guarantee assumes that an attacker cannot replace or bypass U-Boot, its pin, or its boot policy. Independent enforcement is needed if the classical boot authority becomes forgeable.
    \item \textbf{Protected provisioning:} a deployment must protect the integrity of the anchor and its update policy. TPM/HSM integration, trusted measurement, and recovery policy require separate validation.
\end{itemize}

\subsection{Threat Model and Security Boundary}
\label{sec:threat-model}

The authorization goal is to accept only kernel byte strings signed by the private key corresponding to the installed SPKI pin. For this conditional guarantee, an attacker may replace the kernel, certificate, and detached signature, but cannot modify the verifier, its expected pin, or its enforcement policy. The loader must provide correct buffer bounds, and the verified bytes must remain unchanged through handoff, including against DMA modification. The signing private key is assumed uncompromised; physical fault injection, side-channel attacks, and runtime software exploits are not evaluated.

Under signature-unforgeability and targeted hash-preimage/second-preimage assumptions, a different signing key should fail the pin check, while a modified kernel under the authorized key should fail signature verification. This is an informal security argument, not a proof of the port or parser. Replay of an older correctly signed kernel is not prevented. The detached signature does not authorize an external DTB, boot arguments, root filesystem, or update-version metadata; production systems need to authenticate those inputs and enforce rollback policy separately.

If an attacker can also replace U-Boot after forging its classical signature, the assumptions above no longer hold: the replacement can omit both pinning and ML-DSA verification. Protected storage of a public key does not force malicious code to use it. The RPi experiment is weaker still because both U-Boot and the SD-stored pin are unprotected. It demonstrates execution of the verification path under controlled inputs, not resistance to an attacker controlling the boot media.

\subsection{System Architecture}

\begin{figure}[htbp]
\centering
\includegraphics[width=\columnwidth]{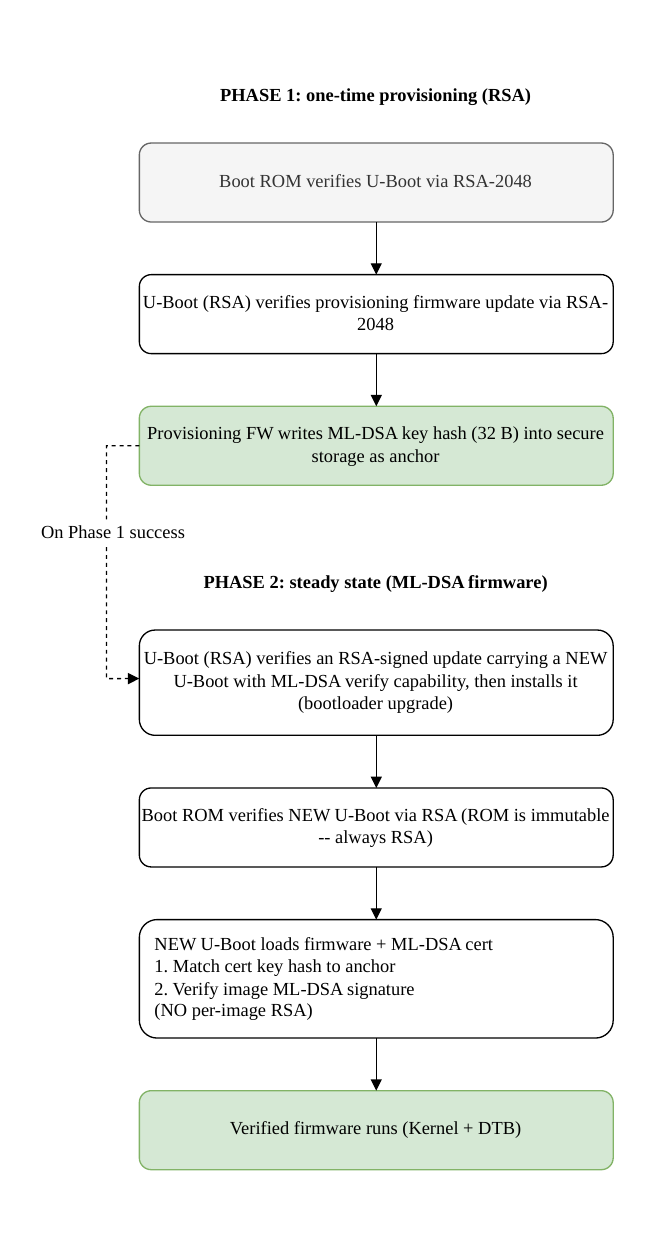}
\caption{Proposed two-phase deployment. Phase~1 would install a protected SHA-256 SPKI pin through an RSA-authenticated update. Phase~2 would install an ML-DSA-enforcing U-Boot and matching kernel. The lower boot chain remains classical. Protected provisioning and the live transition shown here are not evaluated.}
\label{fig:architecture}
\end{figure}

Figure~\ref{fig:architecture} illustrates the proposed deployment sequence, not an experimentally completed migration. Here ``ML-DSA-only'' refers to the kernel-signature algorithm; SPKI authorization also uses SHA-256, and the intended lower boot chain remains classical.

\subsection{Certificate Format for Secure Boot}

The evaluated ML-DSA package requires a single self-signed X.509 certificate alongside the kernel and its detached signature. U-Boot extracts the full DER SPKI and public key, matches SHA-256 of the SPKI against the independently installed pin, and verifies the kernel signature. It does not validate a PKI chain or the certificate's self-signature at boot. The certificate format is implemented; the protected provisioning described below is a deployment proposal.

\subsubsection{Phase-1 Provisioning (RSA-signed payload, no certificate)}
In the proposed Phase~1, the provisioning payload carries the OEM's exact DER-encoded ML-DSA-65 SPKI (1{,}974~bytes), not a new certificate. An existing RSA-authenticated update would cover those bytes. The provisioning code would hash that SPKI and commit its 32-byte SHA-256 digest to protected storage. Hashing only the raw 1{,}952-byte ML-DSA key would produce a different anchor and would not match the evaluated verifier.

\subsubsection{Phase-2 ML-DSA Certificate (self-signed, no RSA)}
Every post-migration firmware image carries this certificate; it contains \emph{no} RSA public key or RSA signature:

\begin{lstlisting}
MLDSACert (tested X.509 DER: 5548 B):
  tbsCertificate:
    subjectPublicKeyInfo:
      algorithm  id-ML-DSA-65
      subjectPublicKey  (1952 B)
  signatureAlgorithm  id-ML-DSA-65
  signatureValue      ML-DSA-65   (3309 B)
                       // self-signature
\end{lstlisting}

\begin{figure*}[t]
\centering
\begin{minipage}[t]{0.48\textwidth}
\centering
\includegraphics[width=\linewidth]{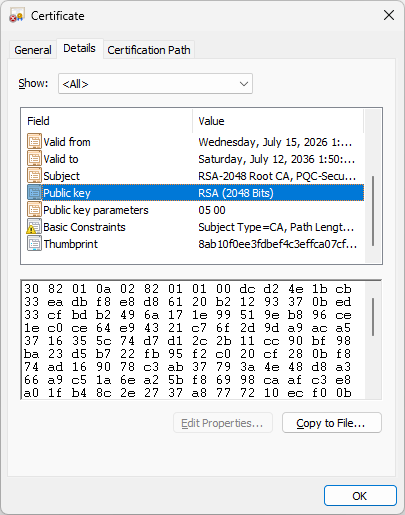}
\end{minipage}\hfill
\begin{minipage}[t]{0.48\textwidth}
\centering
\includegraphics[width=\linewidth]{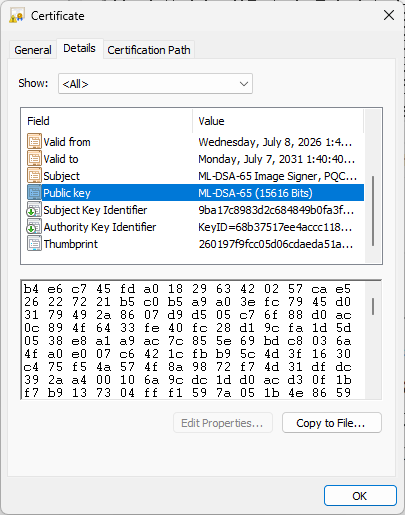}
\end{minipage}
\caption{Illustrative RSA and ML-DSA certificate structures. The measured profiles and exact sizes are specified in Table~\ref{tab:sizes}; these illustrations are not evidence of a hardware-authenticated boot chain. At runtime, authorization uses the SPKI pin and detached kernel signature. Certificate self-signatures are checked only during offline artifact preparation.}
\label{fig:cert-profiles}
\end{figure*}

The certificate is self-signed with the ML-DSA key, but runtime trust derives from the SHA-256 SPKI pin, not from the self-signature. The tested DER file includes the 1{,}952-byte public key, a 3{,}309-byte certificate signature, and X.509 structure and metadata. The separate 3{,}309-byte kernel signature authenticates the kernel, a different message. RSA is absent from this per-kernel verification path. Certificate sizes and fields are profile-dependent (Fig.~\ref{fig:cert-profiles}).

\subsection{U-Boot Modification Design}

We add a certificate-based verification command and supporting crypto code to U-Boot. The integration has three parts:

\subsubsection{Image Signing (Build Time)}
Host-side OpenSSL generates detached signatures over the kernel bytes: PKCS\#1~v1.5 with SHA-256 for RSA-2048 and pure ML-DSA-65 with an empty context for ML-DSA. The QEMU experiment reuses existing signatures; the RPi packaging script signs the uncompressed kernel. The signing key is transported in a self-signed X.509 certificate and authorized by the SPKI pin, not by a control-DTB ML-DSA key. The package contains the kernel, its detached signature, and the certificate. In the RPi workflow, \texttt{mkimage} packages the boot-command script; it does not generate the kernel signature.

\paragraph{Alternative: FIT-native dual signatures (not implemented)}
A FIT-native migration could carry classical and ML-DSA signatures, but would require host signing support, a defined signed representation, and verifier support not evaluated here. Trusted control-DTB policy, rather than the mere presence of two signature nodes, must require the intended signatures and an all-required-keys policy where both are mandatory. Accepting either algorithm would permit downgrade to the weaker one. No compatibility or security result for this alternative is inferred from the detached-signature experiment.

\subsubsection{Verification Engine (Boot Time)}
The implemented ML-DSA path combines bounded certificate extraction, hash-based key authorization, and lattice-based signature verification:

\begin{algorithmic}[1]
\REQUIRE Firmware image, its ML-DSA signature, the ML-DSA certificate, and the on-device trust anchor
\STATE \textbf{Parse the key:} validate the supported DER profile and extract the complete SPKI and ML-DSA-65 key. On failure, \textbf{deny boot}.
\STATE \textbf{Step 1 - Trust the key:} compute SHA-256 of the complete DER SPKI and compare all 32 digest bytes against the installed pin. On mismatch, \textbf{deny boot}.
\STATE \textbf{Step 2 - Trust the firmware:} verify the image's ML-DSA signature using that key. On failure, \textbf{deny boot}.
\STATE \textbf{Authorize boot.}
\end{algorithmic}

The runtime policy does not verify the certificate self-signature or authorize its identity and validity metadata. Step~1 uses SHA-256; Step~2 uses ML-DSA-65. No per-kernel RSA operation occurs. The pin comparison uses a fixed-trip-count loop without early exit; a constant-time claim for a compiled target requires inspection of the emitted code and does not extend to the entire parser. Authorization remains subject to the verifier-integrity assumptions in Section~\ref{sec:threat-model}.

\subsubsection{Trust Anchor Storage}
For devices migrated in the field, the trust anchor is the 32-byte SHA-256 hash of the OEM's ML-DSA-65 public key, written into secure storage (HSM, Secure Element, or protected flash) by the Phase-1 provisioning image (Sections~\ref{sec:provisioning} and~\ref{sec:hash-opt}). At boot, U-Boot hashes the public key carried in each firmware's ML-DSA certificate and matches it against this anchor before use. For new devices provisioned at the factory, the full 1{,}952-byte ML-DSA-65 public key can instead be embedded directly in U-Boot's control device tree blob (DTB), which the Boot ROM's RSA verification of U-Boot already authenticates. Either way the anchor is rooted under the existing RSA verification of U-Boot, forming the chain OTP$\rightarrow$RSA$\rightarrow$U-Boot (holds ML-DSA anchor)$\rightarrow$ML-DSA$\rightarrow$Firmware.

\subsection{Firmware Signing Workflow}

The evaluated artifact-preparation and verification workflow is:

\begin{enumerate}[leftmargin=2em]
    \item \textbf{Trusted key selection:} use the existing RSA-2048 and ML-DSA-65 signing keys and derive their complete DER SPKIs offline. Compute the expected SHA-256 pins independently of runtime certificate delivery. Production signing-key protection is outside this experiment.
    \item \textbf{Certificate creation:} generate a self-signed certificate for each algorithm, check its self-signature offline, and confirm that its SPKI matches the trusted encoding.
    \item \textbf{Kernel signing:} preserve the original detached signatures for the QEMU payload; use OpenSSL to sign and independently verify the RPi uncompressed kernel for each algorithm.
    \item \textbf{Package loading:} load the kernel, detached signature, and DER certificate into separate buffers. The expected pin is embedded in QEMU or loaded separately from SD in the RPi laboratory configuration.
    \item \textbf{Verification:} invoke the selected U-Boot backend, which parses the certificate, checks the SPKI pin, and verifies the kernel signature. The ML-DSA backend does not fall back to RSA. The RPi script attempts kernel handoff only after successful verification; this script is not itself an authenticated production boot policy.
\end{enumerate}

\subsection{Two-Phase PQC Migration Protocol}
\label{sec:provisioning}

The following protocol is a deployment proposal, not a measured result. Its cryptographic requirement is that an existing trusted authority authenticate the new SPKI before it becomes an authorization anchor. A single RSA-authenticated update can provision the pin and install the verifier without circular trust; the circularity arises only if untrusted incoming key material authenticates itself. We use two phases to separate provisioning confirmation from enforcement rollout, not because two transactions are cryptographically necessary.

\subsubsection{Phase 1: Key Provisioning (RSA-authenticated)}

While the existing RSA update authority remains trusted, the OEM would deploy a provisioning image carrying the exact DER SPKI and authenticated deployment metadata. The proposed steps are:

\begin{enumerate}[label=\alph*), leftmargin=2em]
    \item Generate an ML-DSA-65 key pair and protect the signing private key using an appropriate signing service or HSM.
    \item Include the 1{,}974-byte DER SPKI in the authenticated provisioning payload. Bind the intended device or product, key purpose, and update version into the authenticated update policy.
    \item Authenticate the complete provisioning package using the existing trusted update chain before executing its provisioning logic.
    \item Compute SHA-256 over the authenticated SPKI and commit the 32-byte pin to integrity-protected storage. Confirm durable storage before reporting success; interruption must not corrupt the active boot state.
    \item Protect provisioning state against unauthorized replacement or replay. Version counters and recovery transitions need an independently enforced policy; a flag alone is insufficient.
\end{enumerate}

\subsubsection{Phase 2: U-Boot Update (ML-DSA enforcement)}

After durable pin installation is confirmed, the OEM would deliver an ML-DSA-capable U-Boot together with a matching kernel, certificate, and detached signature through the still-trusted RSA update path. A production transaction must keep the bootloader, kernel, pin state, and boot-selection metadata consistent:

\begin{enumerate}[label=\alph*), leftmargin=2em]
    \item The new U-Boot reads the installed SPKI pin and enforces certificate parsing, pin comparison, and ML-DSA kernel verification. Its authentication by earlier boot stages remains platform-specific and classical in the target deployment model.
    \item Each kernel package carries its ML-DSA-65 certificate and detached signature, with no per-kernel RSA fallback.
    \item Trial boot and recovery must select a consistent artifact set. A/B storage alone does not guarantee atomicity; durable commit metadata, authenticated selection, and recovery behavior are also required.
    \item Once migration is committed, independently enforced rollback policy must prohibit a return to RSA-only kernel acceptance. Merely storing a pin is not evidence that enforcement is active.
\end{enumerate}

When U-Boot and the kernel are installed through a power-loss-safe atomic update mechanism, interruption need not leave a new ML-DSA-enforcing U-Boot paired with the old RSA-only kernel. Before migration is committed, the device may recover to the intact RSA-only chain; after commitment, recovery must preserve ML-DSA enforcement. Such update atomicity is a deployment requirement, not validated here. The net effect is that RSA is removed from the post-migration per-image firmware verification path, even though the Boot ROM root of trust itself remains classical. RSA remains the bootstrap authority in Phase~1 and authenticates subsequent U-Boot updates and U-Boot at boot.

\subsubsection{Trust Anchor Footprint: Why a Hash, Not the Key}
\label{sec:hash-opt}

The evaluated anchor is
\begin{equation}
H=\operatorname{SHA\!\text{-}\!256}(\mathrm{DER}(\mathrm{SPKI}_{\mathrm{ML\!\text{-}\!DSA}})).
\end{equation}
The digest occupies 32~bytes, compared with 1{,}952~bytes for the raw ML-DSA-65 public key or 1{,}974~bytes for its complete DER SPKI: reductions of $61\times$ and approximately $61.69\times$, respectively. This comparison excludes storage-object metadata and access-policy overhead. The full SPKI still travels in each certificate, while the expected digest must be installed independently and integrity-protected; an unauthenticated digest supplied with the image cannot authorize it.

This is a hash commitment, not reversible key compression. Given an honestly installed fixed pin, substitution requires a different usable SPKI with the same digest, corresponding to a targeted preimage or second-preimage problem rather than an arbitrary collision. Generic quantum preimage search for a 256-bit digest has an idealized work factor of order $2^{128}$ hash queries. Consequently, the complete construction must not be described as providing 192-bit quantum security merely because ML-DSA-65 targets category~3. A deployment requiring a stronger hash-authorization margin would need a separately specified and evaluated pin profile.

\subsubsection{Requirements for the Staged Protocol}

\begin{itemize}[leftmargin=2em]
    \item \textbf{Independent authentication:} the existing authority authenticates the new SPKI before the pin is trusted.
    \item \textbf{Power-failure safety:} both pin installation and verifier replacement need durable, recoverable state changes; two phases alone do not prevent bricking.
    \item \textbf{Authenticated confirmation:} fleet telemetry must report the committed device state, not merely that an update was sent.
    \item \textbf{Trusted migration window:} both phases must complete while the existing update authority remains trustworthy. Early provisioning alone does not protect a verifier that can later be replaced through forged RSA authorization.
\end{itemize}

\subsubsection{Single-Phase Alternative and Justification for Two Phases}
\label{sec:single-vs-two-phase}

The same logical end state can be reached with one RSA-authenticated bundle containing the SPKI, verifier, and matching kernel. Its authorization is not circular because RSA authenticates the bundle. The choice between one and two phases concerns operational scheduling and recovery, rather than a different cryptographic trust source:

\begin{itemize}[leftmargin=2em]
    \item \textbf{Staged confirmation:} two phases permit checking durable pin installation across a fleet before enabling enforcement.
    \item \textbf{Separate failure domains:} provisioning and bootloader replacement can be scheduled separately, but each still requires a tested recovery mechanism. A properly implemented single-bundle updater can also check pin installation before committing enforcement.
    \item \textbf{Intermediate-state exposure:} a device with an installed pin but an RSA-only verifier still accepts RSA-authenticated kernels. This state is not post-quantum enforcement and should not be treated as completed migration.
\end{itemize}

Both alternatives need interruption-safe installation and authenticated rollback policy. The two-phase design allows provisioning and enforcement rollout to be scheduled separately, potentially reducing service disruption. Zero-downtime operation depends on platform update capabilities and service redundancy and is not established by this evaluation.

\begin{figure}[t]
\centering
\includegraphics[width=\columnwidth]{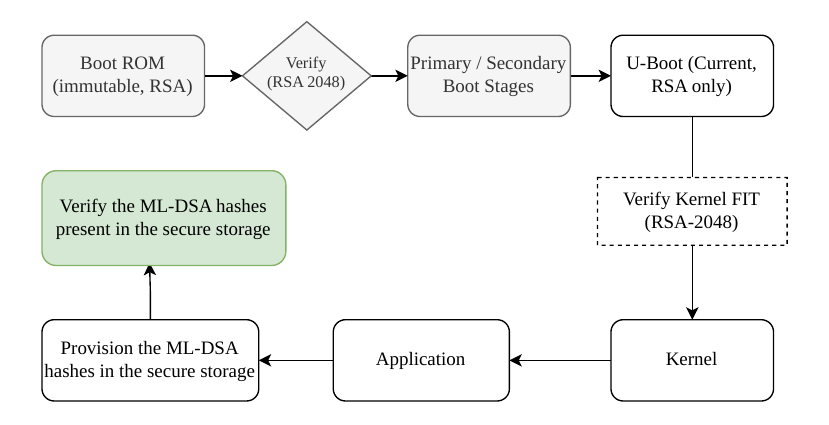}
\caption{Proposed Phase~1 provisioning. The authenticated payload would carry the ML-DSA SPKI; the evaluated pin representation is its 32-byte SHA-256 digest, not the full key depicted schematically. TPM/HSM writes and authenticated provisioning are not demonstrated.}
\label{fig:phase1}
\end{figure}

\begin{figure}[t]
\centering
\includegraphics[width=\columnwidth]{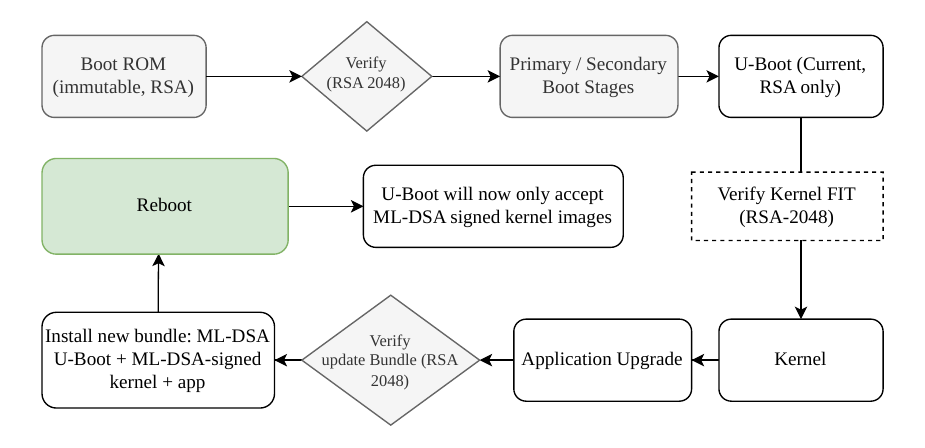}
\caption{Proposed Phase~2 deployment of U-Boot and a matching ML-DSA-signed kernel. U-Boot would authorize the certificate key using the stored SPKI digest. The illustrated update, protected-storage access, and recovery transitions are deployment requirements, not evaluated mechanisms.}
\label{fig:phase2}
\end{figure}

\section{Challenges}
\label{sec:challenges}

Integrating an experimental ML-DSA verifier into U-Boot presents both implementation and deployment challenges:

\subsection{Immutable Boot ROM: The Fundamental Constraint}

For the target class, the Boot ROM's classical signature-verification mechanism cannot be replaced by a U-Boot update. This imposes the following limits:
\begin{itemize}[leftmargin=2em]
    \item We cannot add ML-DSA verification to the Boot ROM layer itself.
    \item Spare OTP capacity, if present, does not by itself add an ML-DSA verification engine to ROM.
    \item The intended lower boot chain remains RSA-based. If RSA becomes forgeable and mutable stages can be replaced, the kernel verifier can be bypassed.
    \item Our changes operate within U-Boot; independent hardware or immutable-policy protections are deployment-specific and outside the measured implementation.
\end{itemize}
This constraint prevents a claim of full-chain post-quantum secure boot from the software verifier alone. Measured boot and anti-rollback can address particular threats only if their measurement and enforcement components remain trusted; their names do not imply protection against a forged replacement verifier.

\subsection{Memory Constraints}

U-Boot's available memory depends on board configuration and boot stage. The resource categories that must be assessed separately are:
\begin{itemize}[leftmargin=2em]
    \item \textbf{Stack:} call frames and automatic storage, requiring stack high-water or static-analysis evidence not collected here.
    \item \textbf{Heap:} key objects and verification workspace; allocator-break growth is observed, but it does not measure peak live allocation.
    \item \textbf{Executable and input storage:} verifier code, kernel buffers, certificates, and signatures. Code-size growth and loaded-image memory are distinct from heap growth during verification.
\end{itemize}
The experiment uses malloc arenas of approximately 4~MiB and preloaded kernel buffers. Its successful execution does not establish a minimum RAM requirement or justify summing unmeasured stack and code-size estimates with allocator-break readings.

\subsection{Freestanding ML-DSA Integration}
The selected OpenSSL ML-DSA implementation requires adaptation to:
\begin{itemize}[leftmargin=2em]
    \item compile against U-Boot's freestanding interfaces rather than a hosted OpenSSL runtime;
    \item use the configured bootloader allocator and SHAKE backend;
    \item expose key decoding and detached-signature verification through the new command path.
\end{itemize}

\subsection{Certificate Parsing Complexity}

The experiment uses a shared restricted parser rather than assuming a general PKI validator in U-Boot~\cite{uboot}. The parser must handle:
\begin{itemize}[leftmargin=2em]
    \item The standardized ML-DSA OID (\texttt{id-ML-DSA-65}) and the allowed algorithm parameters in the tested certificate profile.
    \item Much larger key and signature fields (1{,}952-byte public key, 3{,}309-byte signature).
    \item Larger DER certificates: 5{,}548~bytes for the tested ML-DSA profile versus 815~bytes for RSA, with strict length and field-boundary checks.
\end{itemize}

\subsection{Backward Compatibility and Migration}

The target end state is ML-DSA-only kernel-signature verification, not an entirely ML-DSA boot chain. A field updater must coordinate the verifier and kernel transition, and the immutable classical boot dependency remains after migration. Compatibility and recovery behavior are not inferred from the two separately tested verifier configurations.

\section{Tackling the Challenges}
\label{sec:tackling-challenges}

\subsection{Addressing immutable Boot ROM}

The implementation does not overcome ROM immutability; it moves kernel-signature verification to ML-DSA while retaining the lower trust limitation. Under the assumptions in Section~\ref{sec:threat-model}, the installed pin authorizes the certificate key and ML-DSA authenticates the kernel. If RSA compromise permits replacement of U-Boot, that replacement can skip verification. Complementary mechanisms would need the following properties before supporting a stronger deployment claim:

\begin{itemize}[leftmargin=2em]
    \item \textbf{Trusted measurement:} a measurement root that the attacker cannot replace must measure the actual executable before it runs. An untrusted U-Boot cannot be relied upon to measure itself honestly.
    \item \textbf{Attestation and external enforcement:} fresh, authenticated evidence may allow an external service to deny access to an unapproved device state. The attestation credentials and verification protocol must themselves remain secure against the assumed adversary; classical attestation signatures may also be vulnerable to a CRQC. Detection or service quarantine does not prevent earlier local execution.
    \item \textbf{Anti-rollback enforcement:} a trusted component must compare authenticated version information with protected state. A nondecrementable counter alone does not stop a forged verifier that ignores the counter or asserts a newer version.
    \item \textbf{Protected resources:} hardware-enforced policies can gate secrets or services on trusted measurements. Refusing access to a public ML-DSA key or its digest cannot force a malicious verifier to perform a signature check.
\end{itemize}

None of these mechanisms is integrated or tested in this evaluation. Preventing execution after classical signature compromise requires an independent trusted enforcement path, such as a PQC-capable immutable verifier or a platform-specific mechanism that prevents unauthorized replacement of the enforcing stage. Availability and correct configuration of such a mechanism cannot be assumed for all deployed devices.

\subsection{Addressing memory constraints}

The port limits dependencies to the functionality needed by the U-Boot verification path:

\begin{itemize}[leftmargin=2em]
\item \textbf{In-place NTT:} The port retains in-place polynomial transforms from the underlying implementation; no separate memory-saving comparison is measured.
\item \textbf{SHAKE-based message hashing:} The ML-DSA verification path hashes the kernel image with SHAKE-256; in the current implementation the image buffer is passed to verification as a single message input rather than chunked streaming updates.
\item \textbf{Configured workspace:} Key and verification objects use the bootloader allocator. Successful tests establish execution within the selected arena, not a peak-workspace bound.
\item \textbf{Boot-path-focused integration:} U-Boot integrates the verification path, while key generation and signing remain host-side workflows.
\end{itemize}

For the certificate-based QEMU experiment, ML-DSA advances the allocator break by 69{,}632~bytes on ARM64 and 65{,}536~bytes on RV64, whereas RSA shows no advance. The retained RPi captures show no break growth for either algorithm. These are allocator-state observations, not peak allocation or a demonstrated reduction relative to unmodified OpenSSL. Earlier measurements from different verification configurations are not combined with this experiment.

\subsection{Porting an ML-DSA Verifier into U-Boot}
Rather than re-implementing lattice cryptography from scratch, we ported the OpenSSL~3.5 ML-DSA-65 code path into U-Boot’s freestanding environment and added a minimal integration layer. Our implementation preserves the core OpenSSL ML-DSA algorithm code while excluding OpenSSL runtime infrastructure not required for boot-time verification. The port includes:

\begin{itemize}[leftmargin=2em]
\item Replacing OpenSSL/runtime-dependent interfaces with freestanding compatibility layers suitable for U-Boot integration.
\item Replacing OpenSSL's EVP/provider SHAKE backend with a minimal EVP-compatible SHAKE-128/256 (FIPS~202) shim backed by a compact public-domain Keccak (FIPS~202) implementation, removing the dependency on the full OpenSSL runtime at boot.
\item Integrating the ported sources into the U-Boot build as a dedicated ML-DSA module, while maintaining a standalone host-validation workspace for reproducibility.
\item Adding Kconfig option \textbf{\texttt{CONFIG\_MLDSA\_VERIFY}} to enable/disable at build time.
\end{itemize}

\subsection{Addressing certificate parsing complexity}

The self-signed X.509 certificate accompanying each kernel image is a required input to our verification design. Both the RSA-2048 baseline and the ML-DSA-65 configuration require U-Boot to parse the certificate, authenticate its public key against an independently provisioned hash, and use that key to verify the kernel signature. The certificate is not replaced by a pre-extracted raw public key.

The certificate-processing path follows the same sequence for both algorithms:
\begin{itemize}[leftmargin=2em]
  \item Parse the DER/X.509 structure with bounded length and field checks, rejecting malformed, truncated, or unsupported encodings.
  \item Decode \texttt{SubjectPublicKeyInfo}, check the algorithm identifier and parameters, and extract the RSA-2048 key or the 1{,}952-byte ML-DSA-65 key. ML-DSA key extraction recognizes the \texttt{id-ML-DSA-65} OID.
    \item Compute \texttt{SHA-256} over the complete extracted DER SPKI and compare all 32 bytes with the installed pin using the fixed-trip-count comparison. Provisioning and verification must hash exactly the same encoding. Reject the image on a mismatch. The pin must be integrity-protected in deployment; the RPi SD pin is not.
  \item Use the authenticated key to verify the kernel's detached signature: RSA-2048 in the baseline or ML-DSA-65 after migration. Authorize boot only if verification succeeds.
\end{itemize}

The certificate's self-signature is distinct from the kernel signature. Trust in the signing key comes from the independently provisioned hash, not from the certificate being self-signed; neither CA-chain validation nor verification of the certificate's self-signature is required by this policy. Certificate identity, validity, and other metadata are not treated as authenticated authorization claims solely because the public-key hash matches.

The required timing boundary includes certificate parsing, public-key hashing and anchor comparison, and kernel-signature verification on both paths. Artifact loading and anchor provisioning are outside that boundary. Bounded parsing is a memory-safety requirement, not a claim that the entire certificate parser executes in constant time.

\subsection{Addressing Backward Compatibility and Migration}

The evaluated builds exercise the RSA and ML-DSA verification paths separately. The proposed two-phase migration (Section~\ref{sec:provisioning}) would add the following deployment work:

\begin{enumerate}[leftmargin=2em]
    \item \textbf{Provisioning:} authenticate the exact ML-DSA SPKI through the current update authority, durably install its digest, and confirm the protected state.
    \item \textbf{Enforcement:} install the verifier and matching kernel through an interruption-safe update transaction, then prevent regression to RSA-only kernel acceptance through trusted boot and rollback policy.
\end{enumerate}

The experiment does not implement either transaction or demonstrate backward-compatible updates, downtime behavior, or recovery after power loss. An installed pin without an enforcing verifier is only a provisioned intermediate state.

\section{Experimental Evaluation}
\label{sec:experimental}

The evaluation addresses two questions: what heap and signed-image storage overhead the integrated ML-DSA path adds relative to RSA-only U-Boot, and how much additional verification latency it incurs. We first describe the measurement scope, then examine memory and storage overhead followed by verification performance, and finally summarize what the available evidence establishes.

\subsection{Experimental Setup and Measurement Methodology}

The hardware target is a Raspberry~Pi~4 Model~B (abbreviated RPi throughout this paper), with a quad-core Cortex-A72 processor (nominally 1.5~GHz) and 4~GB RAM. The reported hardware series comprises three verification runs per algorithm, with identical readings of 283~ms for RSA and 1{,}925~ms for ML-DSA at one-millisecond resolution. The retained artifacts contain one representative serial capture per algorithm and a summary CSV reporting the three-run series, not separate raw captures of all six runs. These hardware observations therefore have weaker per-run auditability than the QEMU data. Clock frequency and thermal state were not recorded. We run QEMU~8.2.2 \texttt{virt} machines for ARM64 (\texttt{cortex-a53}) and RISC-V (\texttt{rv64}), each with one virtual CPU, 512~MiB guest RAM, and single-threaded TCG emulation. Both emulator datasets were collected under Ubuntu~24.04 in WSL2 (Linux~6.6.87.2) on an Intel Core i7-12800H host. They characterize these emulator configurations, not native processor performance.

The QEMU builds use patched U-Boot~2025.07 sources and GCC~13.3.0 cross-compilers for \texttt{aarch64-linux-gnu} and \texttt{riscv64-linux-gnu}, with \texttt{-Os} optimization. The RV64 build uses the machine-mode target without OpenSBI. The representative Raspberry~Pi ML-DSA capture identifies U-Boot~2025.07 and RPi~4 Model~B. The hardware and emulator builds are separate configurations.

We compare \textbf{RSA-2048} and post-migration \textbf{ML-DSA-65} using the same certificate-based verification policy. Each kernel package supplies the kernel image, its detached signature, and a self-signed X.509 certificate containing the signing public key. On both paths, U-Boot parses the DER certificate, hashes the extracted public-key encoding, compares it against an independently provisioned anchor, and uses the authenticated key to verify the kernel signature. RSA uses PKCS\#1~v1.5 with SHA-256; ML-DSA uses ML-DSA-65 with an empty context. No RSA verification occurs in the ML-DSA path. All reported verification timings include certificate parsing; raw-key-only verification is outside the scope of this evaluation.

The comparison models replacement of a legacy RSA-2048 configuration with ML-DSA-65, not algorithms at equal security strength. RSA-2048 is conventionally associated with approximately 112-bit classical security and is not post-quantum secure; ML-DSA-65 targets NIST category~3. Algorithm choice, security parameters, message hashing, and target-specific implementation all contribute to the measured cost. The observed ratios are not universal overhead factors for PQC.

\begin{figure*}[t]
\centering
\includegraphics[width=\textwidth,height=0.72\textheight,keepaspectratio]{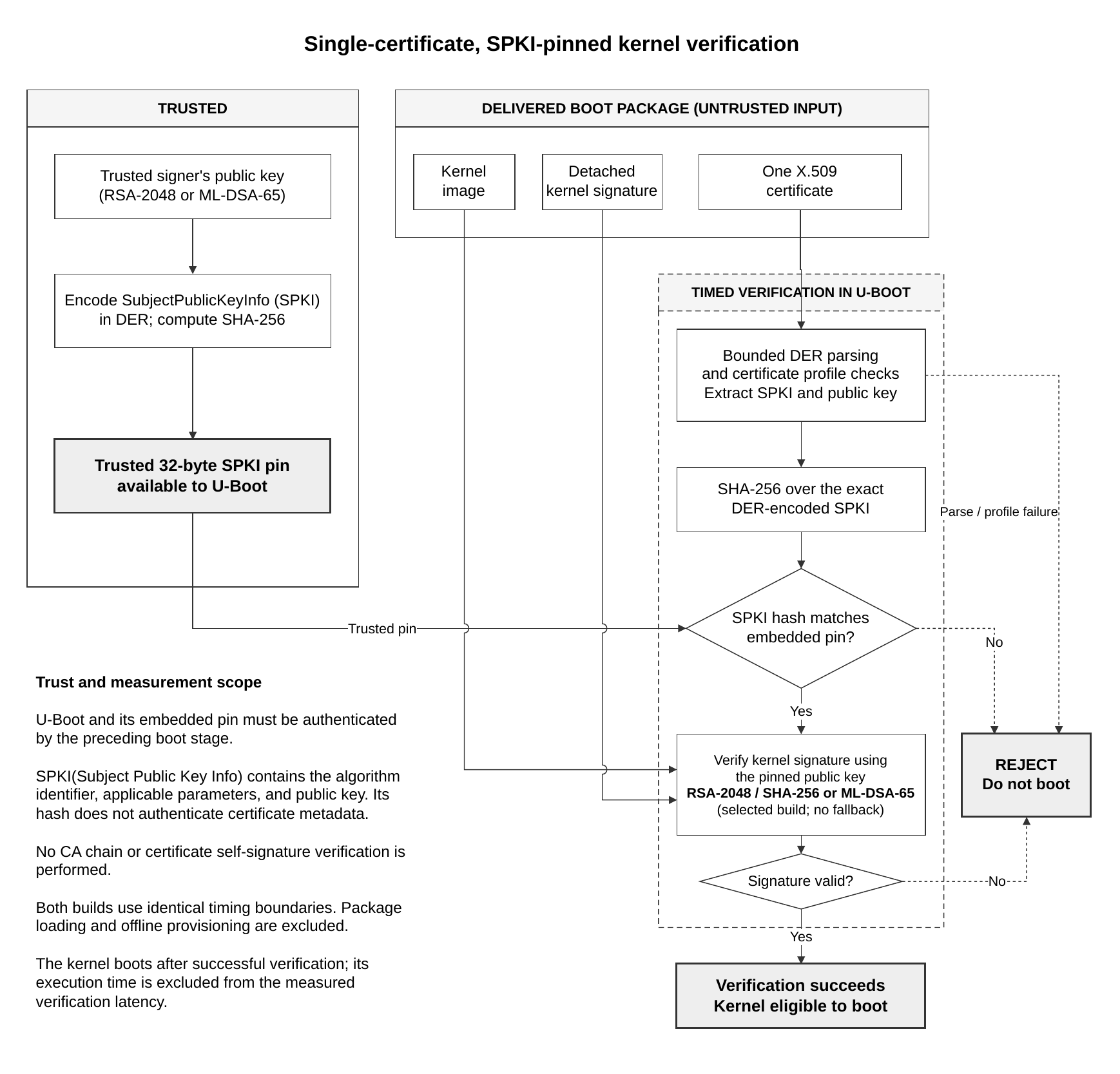}
\caption{Single-certificate, SPKI-pinned kernel verification for RSA-2048 and ML-DSA-65. The diagram depicts the intended protected-pin design; the RPi experiment instead loads an unprotected pin from SD storage. The timed interval includes certificate parsing and key extraction, SPKI hashing and pin comparison, and detached kernel-signature verification. Package loading and subsequent kernel execution are excluded; no CA-chain or certificate self-signature verification is performed at runtime.}
\label{fig:boot-verification-hash-check}
\end{figure*}

Figure~\ref{fig:boot-verification-hash-check} illustrates the shared verification workflow and its measurement boundaries. The pin is precisely defined as SHA-256 over the complete DER-encoded \texttt{SubjectPublicKeyInfo} (SPKI), including its SEQUENCE tag and length, algorithm identifier and parameters, and public-key BIT STRING. Pins are generated offline from the existing trusted signing keys. The QEMU builds embed the pin, whereas the RPi builds load the 32-byte pin from writable SD storage before timing. The latter is an unprotected test configuration: replacing the SD pin and signing artifacts together defeats authorization. U-Boot itself is unsigned in the RPi experiment; neither hardware-rooted secure boot nor TPM/HSM provisioning is demonstrated. The certificate self-signature is checked offline when preparing the artifacts, but is not verified at boot: runtime authorization depends on the SPKI pin and the kernel signature, not a CA chain or certificate metadata. A protected U-Boot and anchor remain deployment requirements.

Both configurations use the same restricted, allocation-free DER/X.509 parser, with a 16{,}384-byte input limit and a 1{,}024-TLV processing budget. It checks field boundaries, minimal DER lengths, supported algorithm parameters, and key sizes. RSA is restricted to a 2{,}048-bit modulus with exponent 65{,}537; ML-DSA-65 carries a 1{,}952-byte key. The certificate profile requires matching issuer and subject Names and a limited extension allowlist; unsupported profiles are rejected. This is bounded certificate key extraction, not general RFC~5280 path validation, revocation checking, or enforcement of validity dates.

All emulator runs use the identical 10{,}461{,}790-byte signed kernel payload and the existing detached signatures. The signing keys are checked against the original signatures and trust anchors before generating the self-signed certificates. On RV64, the ARM kernel image is treated solely as a byte buffer; no kernel execution is attempted. The harness loads the kernel, signature, and complete DER certificate into separate guest-RAM buffers and passes their actual lengths to U-Boot. The timer starts immediately before \texttt{image\_verify\_x509()} and stops immediately after it returns, enclosing \textbf{certificate parsing, SPKI hashing and pin comparison, and kernel-signature verification}. The resolution of the timer is one millisecond. Allocation readings, stage-result printing, artifact loading, and kernel handoff are outside the interval. Firmware transport, update installation, secure-storage access, and live migration remain outside the scope (Section~\ref{sec:provisioning}).

For each emulated architecture, we collect 30 fresh-VM runs per configuration, alternating RSA and ML-DSA, with one timed verification per VM. All valid-input runs succeed, and we report the arithmetic mean and sample standard deviation without discarding long observations. Within each architecture, the configurations share the payload and malloc-arena setting, with verifier-specific code and authentication artifacts. ARM64 uses the Mbed TLS SHA-256 backend, whereas RV64 uses U-Boot's legacy SHA-256 backend, a further confounder in cross-architecture comparisons. Raw serial logs, per-run CSVs, configurations, and binary/payload hashes are retained with the benchmark artifacts. These measurements exclude image-loading time, total device boot time, and maximum RAM consumption.

\subsection{Memory and Storage Overhead}
\label{sec:memory-storage}

\textbf{Runtime heap.} Both supplied Raspberry~Pi~4 captures report a 4{,}210{,}688-byte malloc arena and an allocator break at offset 737{,}280~bytes before and after verification: zero observed allocator-break growth for both RSA and ML-DSA. This does not imply zero allocation or zero working memory; allocations may be satisfied within an already established arena without advancing the break. The captures do not measure peak/live heap or stack usage and do not identify the cause of the difference from QEMU.

Every successful certificate-based QEMU run shows zero allocator-break growth for RSA. ML-DSA shows 69{,}632~bytes (68~KiB) on ARM64 and 65{,}536~bytes (64~KiB) on RV64. ARM64 reports a 4{,}456{,}448-byte arena, with the break moving from offset 36{,}864 to 106{,}496~bytes for ML-DSA; RV64 reports a 4{,}325{,}376-byte arena and offsets 53{,}248 to 118{,}784~bytes. These are observed allocator states for the complete instrumented paths, not peak memory usage or algorithm-only costs. The parser itself does not perform any heap allocation; differences from earlier build configurations do not isolate parsing memory overhead.

\textbf{Certificate and signature sizes.} Table~\ref{tab:sizes} reports the actual DER certificate and detached firmware-signature files consumed by this experiment; no FIT-node or combined-image overhead is inferred. Both certificates use a self-signed v3 profile with a common-name subject, serial number 1, a ten-year validity interval, and basic-constraints, key-usage, subject-key-identifier, and authority-key-identifier extensions. Certificate size depends on the profile and encoded field values, not only the algorithm. The DER files already contain the public keys and certificate self-signatures; the detached kernel signatures are separate artifacts. The full SPKI encodings hashed at boot occupy 294~bytes for RSA and 1{,}974~bytes for ML-DSA, while each embedded trust-anchor digest occupies 32~bytes.

\begin{table}[htbp]
\centering
\caption{DER certificate and detached firmware-signature sizes.}
\label{tab:sizes}
\begin{tabular}{@{}lrr@{}}
\toprule
\textbf{Artifact} & \textbf{RSA-2048} & \textbf{ML-DSA-65} \\
\midrule
Self-signed X.509 (DER) & 815~B & 5{,}548~B \\
Detached firmware signature & 256~B & 3{,}309~B \\
\bottomrule
\end{tabular}
\par\smallskip
\begin{minipage}{\columnwidth}
\footnotesize
Measured file sizes for the tested certificate profile. Both DER certificates are parsed inside the timed interval. The second row is the kernel signature, not the certificate self-signature.
\end{minipage}
\end{table}

The certificate-plus-detached-signature totals are 1{,}071~bytes for RSA and 8{,}857~bytes for ML-DSA, a 7{,}786-byte increase for this profile, excluding the kernel, pin, filesystem, and packaging overhead. The certificate self-signature is already included in the DER size and is not counted again. These totals are storage costs, not runtime workspace measurements. Neither the artifact sizes nor allocator-break growth quantify the increase in the U-Boot executable itself. An unchanged allocator break does not establish free-list occupancy or peak headroom; successful runs in these arenas do not establish suitability for substantially smaller RAM budgets.

\FloatBarrier

\subsection{RSA and ML-DSA Performance Across Platforms}

\begin{figure*}[t]
\centering
\begin{minipage}[t]{0.48\textwidth}
\vspace{0pt}
\centering
\includegraphics[width=\linewidth]{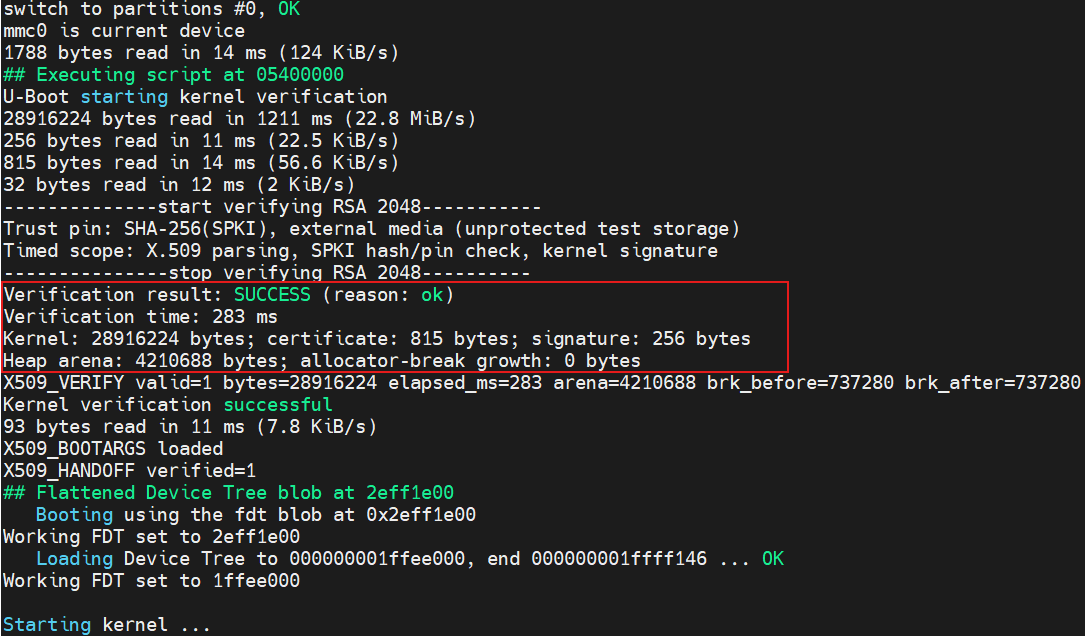}
\caption{Retained representative RPi RSA-2048 excerpt: 283~ms and zero allocator-break growth. The reported three-run series has identical timings; only one serial capture is archived. The full capture reaches U-Boot's ``Starting kernel ...'' message, not completed OS boot.}
\label{fig:rsa-boot-log}
\end{minipage}\hfill
\begin{minipage}[t]{0.48\textwidth}
\vspace{0pt}
\centering
\includegraphics[width=\linewidth]{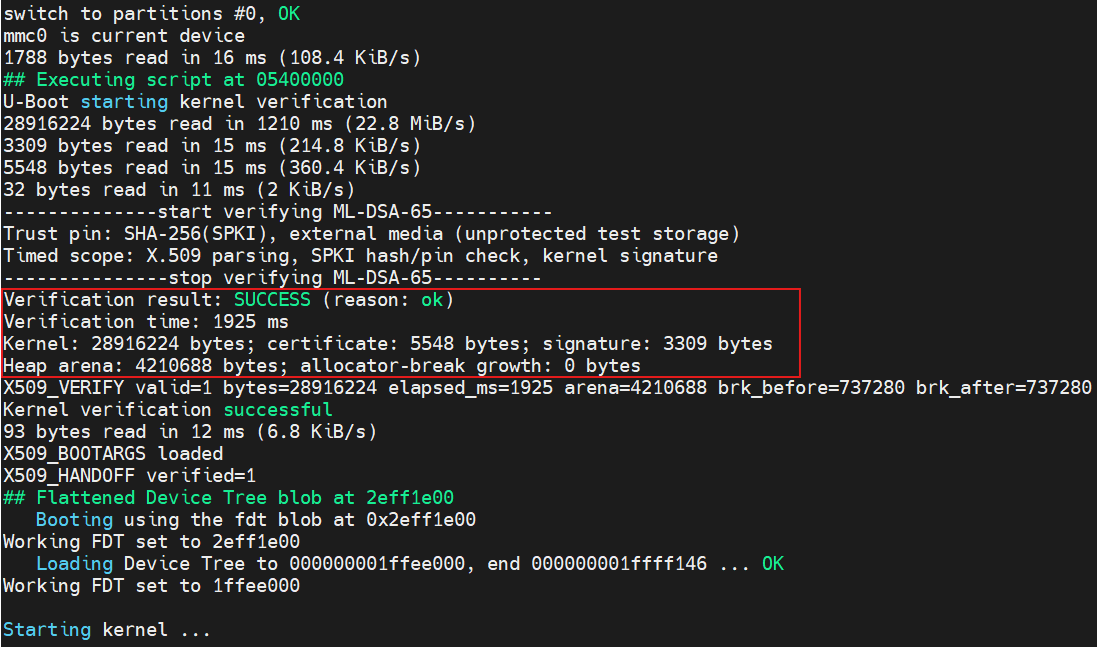}
\caption{Retained representative RPi ML-DSA-65 excerpt: 1{,}925~ms and zero allocator-break growth. The reported three-run series has identical timings; only one serial capture is archived. The capture reaches U-Boot's ``Starting kernel ...'' message, not completed OS boot.}
\label{fig:pqc-boot-log}
\end{minipage}
\par\smallskip
\includegraphics[width=\textwidth,height=0.40\textheight,keepaspectratio]{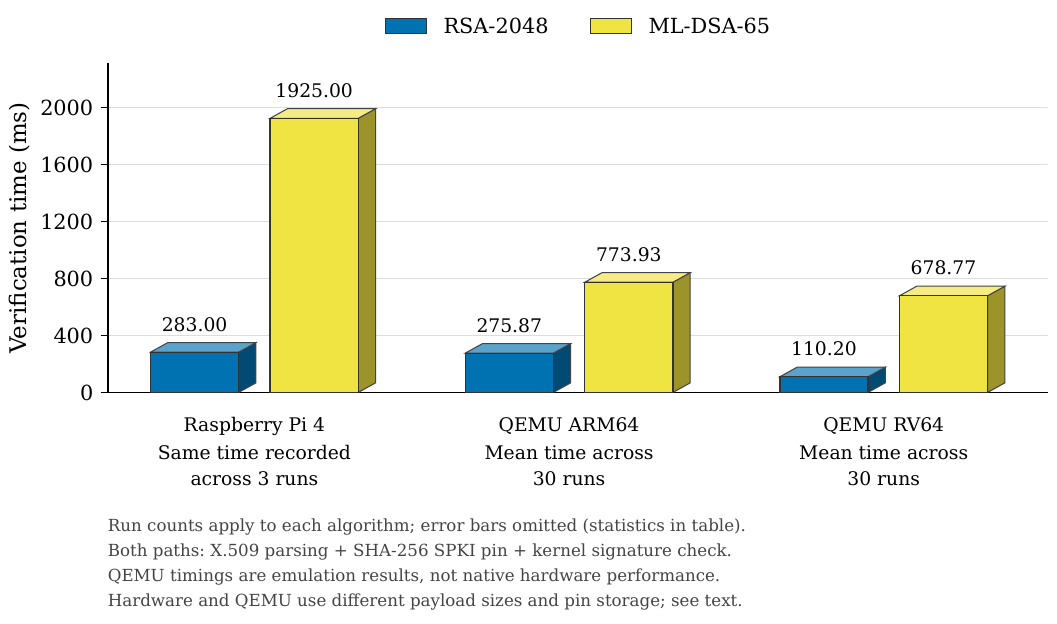}
\caption{Certificate parsing, SPKI-pin checking and kernel-signature verification latency. RPi: reported three-run series with identical readings, supported by one retained capture per algorithm; QEMU: means of 30 individually logged runs. Error bars are omitted; see Table~\ref{tab:platform-summary}. Different payloads and execution environments preclude direct hardware/emulator speed comparisons.}
\label{fig:platform-performance}
\end{figure*}

Table~\ref{tab:platform-summary} reports mean $\pm$ sample standard deviation over 30 QEMU runs per configuration and the common recorded timing in the reported three-run series per algorithm on Raspberry~Pi~4. Figures~\ref{fig:rsa-boot-log} and~\ref{fig:pqc-boot-log} show the retained representative hardware verification excerpts. Figure~\ref{fig:platform-performance} displays both datasets, with reported run counts labeled. Comparisons between algorithms use the same payload within each platform; hardware/emulator speed comparisons are not controlled because payload sizes and configurations differ.

\begin{table}[htbp]
\centering
\caption{X.509 parsing through kernel-verification completion.}
\label{tab:platform-summary}
\begin{tabular}{@{}lrr@{}}
\toprule
\textbf{Platform} & \textbf{RSA-only} & \textbf{ML-DSA-only} \\
\midrule
Raspberry Pi 4$^{\dagger}$ & $283$~ms & $1{,}925$~ms \\
QEMU ARM64 & $275.87 \pm 6.72$~ms & $773.93 \pm 22.96$~ms \\
QEMU RV64 & $110.20 \pm 6.10$~ms & $678.77 \pm 22.53$~ms \\
\bottomrule
\end{tabular}
\par\smallskip
\begin{minipage}{\columnwidth}
\footnotesize
QEMU: mean $\pm$ sample standard deviation, $n=30$ per cell, 10{,}461{,}790-byte payload and embedded pin. $\dagger$ RPi: reported $n=3$ per algorithm, with one retained serial capture each and identical summarized times at one-millisecond resolution; 28{,}916{,}224-byte uncompressed payload and SD-loaded pin. Identical readings do not establish zero underlying variability. Both paths time certificate processing through signature verification. Payload and configuration differences preclude direct hardware/emulator speed comparisons.
\end{minipage}
\end{table}

\textbf{RPi hardware observations.} RSA verifies in 283~ms and ML-DSA in 1{,}925~ms in each of three runs per algorithm for the same 28{,}916{,}224-byte uncompressed kernel, an observed difference of 1{,}642~ms and ratio of approximately $6.80\times$. The recorded timings are identical within each algorithm at one-millisecond resolution, but three runs do not establish a statistical bound on latency. In the representative captures, SD image reads take 1{,}211 and 1{,}210~ms, respectively, outside the timer. The RPi command times \texttt{image\_verify\_x509\_sd()}, including its input checks, certificate parsing, SPKI hashing/pin comparison and kernel-signature verification; pin loading, diagnostic output and kernel handoff are excluded. Both screenshots report successful verification and \texttt{X509\_HANDOFF verified=1}, and reach U-Boot's ``Starting kernel ...'' message. Neither screenshot contains Linux or userspace output, so completed OS boot is not established. More hardware repetitions and a specified startup budget are needed to characterize variability and assess deadline compliance.

Under QEMU, the mean added latency is 498.07~ms on ARM64 and 568.57~ms on RV64, calculated from the unrounded run means. The corresponding ML-DSA/RSA ratios are approximately $2.81\times$ and $6.16\times$, respectively. RSA timings span 266--295~ms and 105--136~ms; ML-DSA timings span 748--872~ms and 655--751~ms. The RSA medians are 273 and 108.5~ms; the ML-DSA medians are 769.5 and 673~ms. All 30 valid-image checks per configuration pass on each architecture, and no observations are discarded. These results establish execution of both certificate-based paths, but do not establish that native RISC-V is faster than native ARM: TCG translation, host scheduling, target-specific libraries, and build configurations affect the timings.

The aggregate timing includes certificate parsing and key extraction, SPKI hashing and pin comparison, and firmware-signature verification. It does not separate these stages or internal message hashing, and is not an isolated primitive measurement. Isolating certificate-parsing cost would require controlled stage-level instrumentation within the same build and verification path. The Raspberry~Pi observations are analyzed separately from the QEMU datasets because their payload sizes and configurations differ.

\textbf{Parsing and rejection checks.} Host tests of the shared parser pass 496{,}295 assertions under AddressSanitizer and UndefinedBehaviorSanitizer, including every truncated prefix of both certificates, targeted DER mutations, wrong algorithms, trailing data, independent SPKI/key comparisons, and 40{,}000 deterministic fuzz inputs. Separate fresh-VM tests exercise ten cases for each algorithm and architecture, yielding 40 expected outcomes: 32 rejections and eight acceptances. Modified kernels, modified signatures, and short signatures fail at signature verification; malformed, truncated, trailing-data, and algorithm-mismatched certificates fail at parsing. A valid self-signed certificate for a different supported key, accompanied by a matching kernel signature, fails the pin check. Valid packages and packages with only the certificate self-signature altered are accepted, as expected under key pinning; the latter case confirms that certificate self-signature verification is not part of the policy. Original signed files are unchanged, and these functional-test timings are excluded from Table~\ref{tab:platform-summary}. These bounded tests are not exhaustive parser verification or validation of a complete secure-boot chain.

\subsection{Evaluation Summary and Evidence Limits}

The matched certificate-based experiment measures the complete path from DER/X.509 parsing to kernel-signature verification on both RSA and ML-DSA builds. Under QEMU, ML-DSA completes in 773.93~ms on ARM64 and 678.77~ms on RV64 on average, with observed allocator-break growth of 68 and 64~KiB, respectively; RSA requires 275.87 and 110.20~ms with no break growth. The consumed ML-DSA DER certificate is 5{,}548~bytes and its separate kernel signature is 3{,}309~bytes. These are configuration-specific emulation results, not hardware bounds. Three RPi runs per algorithm record 283~ms for RSA and 1{,}925~ms for ML-DSA on a larger uncompressed image; the representative captures show zero allocator-break growth for both. The SD-pin experiment demonstrates verification execution, not protected trust-anchor storage or full-chain secure boot.

The QEMU results provide repeated-run timing evidence and targeted parsing, key-authorization, and signature-rejection checks. They do not replace a larger Raspberry~Pi measurement series, tests on physical RISC-V hardware, or a controlled image-size sweep. Different target builds prevent direct native-performance comparisons. The test harness supplies trusted buffer addresses and actual lengths; production package-loader validation, input immutability during verification, anti-rollback enforcement, full-chain tamper resistance, and the migration protocol have not been validated here. The following discussion considers deployment implications separately from the measured results.

\FloatBarrier

\section{Discussion}
\label{sec:discussion}


\subsection{Practicality for Real Deployments}
The certificate-based QEMU results demonstrate ML-DSA verification with mean latencies of 773.93~ms on ARM64 and 678.77~ms on RV64, and allocator-break growth of 68 and 64~KiB, respectively. The Raspberry~Pi measurements record 283~ms for RSA and 1{,}925~ms for ML-DSA in each of three runs per algorithm on the same larger uncompressed kernel with an SD-loaded pin. This small sample does not establish the broader timing distribution, peak memory requirements, protected boot enforcement, or compliance with deployment deadlines.

\subsection{Interpreting Verification Latency and Hashing Costs}
The higher ML-DSA latency on Raspberry~Pi cannot be attributed solely to processor performance. Its signed kernel is 28{,}916{,}224~bytes, compared with the 10{,}461{,}790-byte compressed payload verified under QEMU: approximately $2.76\times$ as many bytes. The corresponding RPi-to-QEMU ARM64 ML-DSA latency ratio is approximately $2.49\times$. Pure ML-DSA processes the entire signed message using SHAKE-256, so the larger payload increases message-hashing work. Message hashing is therefore a plausible contributor to the difference, but the aggregate measurements do not isolate its contribution or establish it as the dominant cost. QEMU TCG execution on the host, separate target builds, and hardware clock/cache conditions further confound the comparison. SD loading is outside the timer and does not account for the reported verification latency.

RSA and ML-DSA also use different message-processing algorithms: the RSA baseline uses SHA-256, whereas standard ML-DSA uses SHAKE-based operations specified by FIPS~204~\cite{fips204}. SHA-256 cannot simply replace SHAKE-256 inside ML-DSA without changing the standardized algorithm and breaking interoperability. The SHA-256 SPKI-pin check in our design is a separate key-authorization step, not a replacement for ML-DSA message hashing. Signing a precomputed SHA-256 kernel digest would change the application protocol and its security analysis; it is not equivalent to the pure ML-DSA path evaluated here. Appropriate next steps are identical-payload hardware/emulator experiments, stage-level profiling of message hashing and the remaining verification work, and evaluation of optimized SHAKE implementations. The present results alone do not establish that hardware acceleration is necessary.

\subsection{When to Deploy}
Migration planning should account for device lifetime, update lead time, and uncertainty about future quantum capability. If the provisioning authority relies on RSA, migration must occur while that authority remains trusted. After migration, requiring ML-DSA signatures prevents authorization of modified kernel images without a valid signature, provided the signing key, verifier, trust anchor, and enforcement policy remain secure and rollback cannot restore RSA-only acceptance. This provides resistance to future firmware-signature forgery, not to harvest-now-decrypt-later attacks against encrypted communications; those require separate protection of communication confidentiality. Physical access is not necessarily required to attack the remaining classical boot chain if remote update or recovery interfaces permit RSA-authorized verifier replacement. Rollout timing and service disruption depend on the platform's update and recovery mechanisms and have not been measured here.

\subsection{Limitations}
\begin{itemize}[leftmargin=2em]
    \item \textbf{Replaceable verifier:} given the RSA public key and a CRQC, an attacker may forge authorization for a replacement bootloader if the platform permits replacement. That bootloader can omit ML-DSA checks. A public-key digest in OTP does not remove this risk, and the residual consequence may be arbitrary code execution rather than denial of service alone.
    \item \textbf{Unvalidated trust infrastructure:} protected provisioning, independent verifier-integrity enforcement, trusted measurement, attestation, and anti-rollback are not demonstrated. Their addition would require a platform-specific security argument, not an automatic claim of full quantum resistance.
    \item \textbf{Anchor and key lifecycle:} the measured profile stores a 32-byte SHA-256 SPKI digest. Storage metadata, authorization rules, revocation, rotation, and recovery need additional protected state. The SHA-256 pin has its own security margin, distinct from the ML-DSA parameter category (Section~\ref{sec:hash-opt}).
    \item \textbf{Authorization coverage:} a valid signature permits replay of an older signed kernel. External device trees, boot arguments, and root filesystems are not authenticated by this detached kernel signature; whole-system boot policy requires additional coverage.
    \item \textbf{Platform generalization:} the tests do not establish native RISC-V performance, Cortex-M feasibility, minimum RAM, or startup-deadline compliance. Peak heap and stack usage remain unmeasured.
    \item \textbf{Optimization:} software-only aggregate timings neither isolate bottlenecks nor establish the necessity or expected benefit of a particular hardware accelerator. Optimized SHAKE and stage-level profiling should be evaluated before drawing such conclusions.
    \item \textbf{Algorithm and implementation assurance:} standardization does not validate this port. The tests are not exhaustive correctness, side-channel, or fault-resistance proofs. The ML-DSA-only kernel path provides no independent classical-signature protection if ML-DSA or its implementation fails.
    \item \textbf{Signing-key protection:} production private-key custody and HSM operation are separate from this verifier evaluation.
\end{itemize}

\subsection{Impact on Secure Boot Ecosystem}
The implementation provides a concrete path for adding ML-DSA kernel authentication to U-Boot and a reproducible way to measure its cost under an explicit certificate policy. It can support migration engineering, but higher software layers do not automatically inherit authenticity unless their loading and update paths are also authenticated. Deployment requires protection of the verifier and its policy, complete coverage of security-relevant inputs, and authenticated recovery; the present results do not establish system-wide quantum resilience.

\subsection{Comparison with Attestation-Based Approaches}
A post-quantum signature over a classical public key authenticates the key binding, but does not by itself make RSA signatures on firmware quantum-resistant: an attacker who recovers that RSA private key can still forge payload signatures. Direct ML-DSA kernel signatures address that particular dependency, conditional on the verifier remaining trusted. Remote attestation has a different purpose. Reporting device state for an external policy decision, and its guarantees depend on the measurement root, freshness, credential security, and enforcement point. We therefore do not claim that all attestation-based designs are weaker or that attestation alone prevents execution of a forged bootloader.

\section{Conclusion}

Boot-ROM verification is traditionally RSA-based and cannot be field-upgraded to PQC algorithms. To address this, we implement an SPKI-pinned ML-DSA-65 kernel verifier in U-Boot and describe a staged migration protocol for devices with classical boot roots. According to our experiments conducted in QEMU, certificate parsing, SPKI-pin checking, and kernel verification require 773.93~ms on ARM64 and 678.77~ms on RV64 on average, with allocator-break growth of 68 and 64~KiB, respectively. The detached ML-DSA kernel signature occupies 3{,}309~bytes. The reported three-run Raspberry~Pi series per algorithm on a 28{,}916{,}224-byte uncompressed kernel records 283~ms for RSA and 1{,}925~ms for ML-DSA; the retained representative captures show zero allocator-break growth for both. The hardware test uses unsigned U-Boot and an unprotected SD-stored hash.

The observed RPi latency increase relative to QEMU must be interpreted alongside its larger signed payload and different execution environment, rather than as an intrinsic platform-speed ranking. SHAKE message hashing is a plausible contributor to the increased timing on Raspberry Pi, as it requires multiple loads from the SD card into RAM for its SHAKE operations.

\balance
\bibliographystyle{IEEEtran}
\bibliography{bib}

@inproceedings{shor1994,
  author    = {Shor, Peter W.},
  title     = {Algorithms for Quantum Computation: Discrete Logarithms and Factoring},
  booktitle = {Proceedings of the 35th Annual Symposium on Foundations of Computer Science},
  pages      = {124--134},
  year       = {1994}
}

@article{shor1997,
  author       = {Shor, Peter W.},
  title        = {Polynomial-Time Algorithms for Prime Factorization and Discrete Logarithms on a Quantum Computer},
  journal      = {SIAM Journal on Computing},
  volume       = {26},
  number       = {5},
  pages        = {1484--1509},
  year         = {1997},
  doi          = {10.1137/S0097539795293172},
  eprint       = {quant-ph/9508027},
  archivePrefix = {arXiv},
  primaryClass = {quant-ph}
}

@INPROCEEDINGS{9250806,
  author={Bhatia, Vaishali and Ramkumar, K.R.},
  booktitle={2020 IEEE 5th International Conference on Computing Communication and Automation (ICCCA)}, 
  title={An Efficient Quantum Computing technique for cracking RSA using Shor’s Algorithm}, 
  year={2020},
  volume={},
  number={},
  pages={89-94},
  doi={10.1109/ICCCA49541.2020.9250806}}

@techreport{fips204,
  author      = {{National Institute of Standards and Technology}},
  title       = {Module-Lattice-Based Digital Signature Standard (ML-DSA)},
  institution = {NIST},
  number      = {FIPS 204},
  year        = {2024},
  month       = aug
}

@techreport{fips205,
  author      = {{National Institute of Standards and Technology}},
  title       = {Stateless Hash-Based Digital Signature Standard (SLH-DSA)},
  institution = {NIST},
  number      = {FIPS 205},
  year        = {2024},
  month       = aug
}

@misc{composite-sigs,
  author = {Ounsworth, Michael and Gray, John and Pala, Massimiliano and Klaassen, Johannes},
  title  = {Composite ML-DSA for Use in Internet PKI},
  howpublished = {IETF Internet-Draft, draft-ietf-lamps-pq-composite-sigs},
  year   = {2024}
}

@techreport{cnsa2,
  author      = {{National Security Agency}},
  title       = {Commercial National Security Algorithm Suite 2.0 (CNSA 2.0)},
  institution = {National Security Agency},
  year        = {2022},
  month       = sep
}

@misc{uboot,
  author = {{DENX Software Engineering}},
  title  = {{Das U-Boot -- The Universal Boot Loader}},
  year   = {2024},
  url    = {https://www.denx.de/wiki/U-Boot}
}

@misc{uboot-vboot,
  author = {Glass, Simon},
  title  = {U-Boot Verified Boot},
  year   = {2024},
  note   = {U-Boot Documentation},
  url    = {https://docs.u-boot.org/en/latest/usage/verified-boot.html}
}

@article{pqm4,
  author  = {Kannwischer, Matthias J. and Rijneveld, Joost and Schwabe, Peter and Stoffelen, Ko},
  title   = {pqm4: Testing and Benchmarking NIST PQC on ARM Cortex-M4},
  journal = {IACR Cryptology ePrint Archive},
  number  = {2019/844},
  year    = {2019}
}

@inproceedings{bos2018,
  author    = {Bos, Joppe W. and Renes, Joost and van Vredendaal, Christine},
  title     = {Post-Quantum Cryptography on ARM Cortex-A Processors},
  booktitle = {Security, Privacy, and Applied Cryptography Engineering (SPACE)},
  pages     = {102--121},
  year      = {2018}
}

@misc{arm-tfa,
  author = {{ARM Ltd.}},
  title  = {Trusted Firmware-A Documentation},
  year   = {2024},
  url    = {https://trustedfirmware-a.readthedocs.io/}
}

@techreport{nist-migration,
  author      = {Barker, William and Polk, William and Souppaya, Murugiah},
  title       = {Getting Ready for Post-Quantum Cryptography},
  institution = {National Institute of Standards and Technology},
  type        = {Cybersecurity White Paper},
  year        = {2022},
  month       = may
}

@inproceedings{kampanakis2024,
  author    = {Kampanakis, Panos and Sikeridis, Dimitrios and Dowling, Benjamin},
  title     = {Post-Quantum TLS on the Internet: A Measurement Study},
  booktitle = {Proceedings of the ACM Conference on Computer and Communications Security (CCS)},
  year      = {2024}
}

@inproceedings{alabdulla2026,
  author    = {AlAbdulla, Saoud and Al Samara, Mustafa and Ben Atia, Okba and Bennis, Ismail and Brik, Bouziane},
  title     = {Post-Quantum Cryptography Benchmarking and Crypto-Agile Migration for Quantum-Resilient Network Security},
  booktitle = {Proceedings of the International Wireless Communications and Mobile Computing Conference (IWCMC)},
  address   = {Wuzhou, China},
  publisher = {IEEE},
  year      = {2026},
  doi       = {10.1109/IWCMC69287.2026.11579854}
}

@misc{tls-hybrid,
  author = {Stebila, Douglas and Fluhrer, Scott and Gueron, Shay},
  title  = {Hybrid Key Exchange in TLS 1.3},
  howpublished = {IETF Internet-Draft, draft-ietf-tls-hybrid-design},
  year   = {2024}
}

@inproceedings{gonzalez2024,
  author    = {Gonzalez, Rafael and Martinez, Alberto and Hernandez, Luis},
  title     = {Post-Quantum Secure Boot Architecture for RISC-V Systems},
  booktitle = {Proceedings of the IEEE International Symposium on Hardware Oriented Security and Trust (HOST)},
  year      = {2024}
}

@inproceedings{sikeridis2020,
  author    = {Sikeridis, Dimitrios and Kampanakis, Panos and Devetsikiotis, Michael},
  title     = {Post-Quantum Authentication in TLS 1.3: A Performance Study},
  booktitle = {Proceedings of the Network and Distributed System Security Symposium (NDSS)},
  year      = {2020}
}

@misc{wolfboot,
  author = {{wolfSSL Inc.}},
  title  = {wolfBoot -- Post-Quantum Signatures},
  year   = {2024},
  note   = {wolfBoot Documentation},
  url    = {https://www.wolfssl.com/documentation/manuals/wolfboot/appendix08.html}
}

@article{hndl,
  author  = {Mosca, Michele},
  title   = {Cybersecurity in an Era with Quantum Computers: Will We Be Ready?},
  journal = {IEEE Security \& Privacy},
  volume  = {16},
  number  = {5},
  pages   = {38--41},
  year    = {2018}
}

@techreport{rfc9881,
  author      = {Massimo, John and Kampanakis, Panos and Turner, Sean and Westerbaan, Bas},
  title       = {Internet X.509 Public Key Infrastructure -- Algorithm Identifiers for the Module-Lattice-Based Digital Signature Algorithm (ML-DSA)},
  institution = {Internet Engineering Task Force},
  number      = {RFC 9881},
  year        = {2025},
  month       = mar
}

@inproceedings{melnyk2025hardware,
  title={Hardware anomaly detection in microcontrollers through watchdog-assisted property enforcement},
  author={Melnyk, Maksym and Thomas, Jacob and Wandera, Max and Chathoth, Ajesh Koyatan and Zuzak, Michael},
  booktitle={2025 IEEE International Conference on Consumer Electronics (ICCE)},
  pages={1--6},
  year={2025},
  organization={IEEE}
}

@inproceedings{Chandar,
  author={Chandar M, Siva Bala and S, Arunkumar},
  booktitle={2024 International Conference on Advances in Modern Age Technologies for Health and Engineering Science (AMATHE)}, 
  title={Implementation and Verification of Secure Boot in Embedded Systems}, 
  year={2024},
  volume={},
  number={},
  pages={1-4},
  doi={10.1109/AMATHE61652.2024.10582165}
  }

@techreport{ti_secureboot,
  author      = {{Texas Instruments}},
  title       = {Secure Boot on Embedded {Sitara} Processors},
  institution = {Texas Instruments},
  type        = {White Paper},
  number      = {SPRY305A},
  year        = {2018},
  url         = {https://www.ti.com/lit/wp/spry305a/spry305a.pdf}
}

@misc{qualcomm_secure_boot,
  author       = {Kannisto, Joona},
  title        = {Understanding Secure Boot as Part of the Platform Security Architecture on Modern System-on-a-Chip ({SoC})},
  howpublished = {Qualcomm Developer Blog},
  year         = {2024},
  month        = dec,
  url          = {https://www.qualcomm.com/developer/blog/2024/12/secure-boot-as-part-of-platform-security-architecture-modern-system-on-chip}
}

@misc{renesas_secureboot,
  author       = {Lapczynski, Philip},
  title        = {Achieving a Root of Trust with Secure Boot in Automotive {RH850} and {R-Car} Devices -- Part 1},
  howpublished = {Renesas Blog},
  year         = {2021},
  month        = dec,
  url          = {https://www.renesas.com/en/blogs/introduction-about-secure-boot-automotive-mcu-rh850-and-soc-r-car-achieve-root-trust-1}
}

@misc{paul2020opcua,
      author = {Sebastian Paul and Patrik Scheible and Friedrich Wiemer},
      title = {Towards Post-Quantum Security for Cyber-Physical Systems: Integrating {PQC} into Industrial {M2M} Communication},
      howpublished = {Cryptology {ePrint} Archive, Paper 2021/1563},
      year = {2021},
      doi = {10.3233/JCS-210037},
      url = {https://eprint.iacr.org/2021/1563}
}

\end{document}